\documentclass[10pt,conference]{IEEEtran}

\usepackage{cite}
\usepackage{amsmath,amssymb,amsfonts}
\usepackage{graphicx}
\usepackage{textcomp}
\usepackage[hyphens]{url}
\usepackage{fancyhdr}
\usepackage{hyperref}
\hypersetup{hidelinks}
\usepackage{booktabs}
\usepackage{multirow}
\usepackage{tabularx}
\usepackage{tikz}
\usetikzlibrary{arrows.meta,positioning,fit,calc,shapes.geometric}
\usepackage{algorithm}
\usepackage{algpseudocode}
\usepackage{xcolor}
\usepackage{enumitem}

\newif\ifshowrevisions
\showrevisionsfalse
\newcommand{\rev}[1]{\ifshowrevisions\textcolor{red}{#1}\else#1\fi}

\DeclareMathOperator*{\argmin}{arg\,min}

\definecolor{fsflow}{RGB}{31,119,180}
\definecolor{fsstate}{RGB}{230,126,34}
\definecolor{fsfrontier}{RGB}{44,160,44}
\definecolor{fscoord}{RGB}{117,80,123}

\newcommand{\hpcayear}{2027}

\newcommand{\candbox}{%
  \mathord{\raisebox{0.05ex}{%
    \begingroup
    \setlength{\fboxsep}{0pt}%
    \setlength{\fboxrule}{0.4pt}%
    \fbox{\rule{1.25ex}{0pt}\rule{0pt}{0.85ex}}%
    \endgroup
  }}%
}

\newcommand{\hpcasubmissionnumber}{2568}
\title{FlowShard: Breaking Serialization Bottlenecks in GPU
Graph-Based Search}

\newcommand{\ours}{FlowShard}

\newcommand{\stageflow}{\textcolor{fsflow}{\textsc{Flow Control}}}
\newcommand{\stageclaim}{\textcolor{fsstate}{\textsc{Visited Claiming}}}
\newcommand{\stageexact}{\textcolor{fsstate}{\textsc{Exact-Distance Evaluation}}}
\newcommand{\stagefrontier}{\textcolor{fsfrontier}{\textsc{Frontier Maintenance}}}
\newcommand{\stageselection}{\textcolor{fsfrontier}{\textsc{Frontier Selection}}}
\newcommand{\stagecoord}{\textcolor{fscoord}{\textsc{CTA-Wide Coordination}}}

\def\hpcacameraready{}
\IEEEoverridecommandlockouts

\newcommand\hpcaauthors{Kejing Lu\IEEEauthorrefmark{1}, Yusuke Matsui\IEEEauthorrefmark{2}, Yoshiharu Ishikawa\IEEEauthorrefmark{3}, Chuan Xiao\IEEEauthorrefmark{4}, and Jianbin Qin\IEEEauthorrefmark{5}\textsuperscript{\#}\thanks{\textsuperscript{\#}Corresponding author: Jianbin Qin (qinjianbin@szu.edu.cn).}}
\newcommand\hpcaaffiliation{\IEEEauthorrefmark{1}University of Yamanashi, \IEEEauthorrefmark{2}University of Tokyo, \IEEEauthorrefmark{3}Nagoya University\\
\IEEEauthorrefmark{4}Osaka University, \IEEEauthorrefmark{5}Shenzhen University}
\newcommand\hpcaemail{k.riku@yamanashi.ac.jp, matsui@hal.t.u-tokyo.ac.jp, ishikawa@i.nagoya-u.ac.jp\\
chuanx@nagoya-u.jp, qinjianbin@szu.edu.cn}

\author{
  \ifdefined\hpcacameraready
    \IEEEauthorblockN{\hpcaauthors{}}
      \IEEEauthorblockA{
        \hpcaaffiliation{} \\
        \hpcaemail{}
      }
  \else
    \IEEEauthorblockN{\normalsize{HPCA \hpcayear{} Submission
      \textbf{\#\hpcasubmissionnumber{}}} \\
      \IEEEauthorblockA{
        Confidential Draft \\
        Do NOT Distribute!!
      }
    }
  \fi 
}

\fancypagestyle{camerareadyfirstpage}{%
  \fancyhead{}
  
  \fancyhead[C]{
    \ifdefined\aeopen 
      \includegraphics[width=12mm,height=12mm]{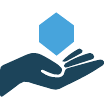}
    \fi 
    \ifdefined\aereviewed
      \includegraphics[width=12mm,height=12mm]{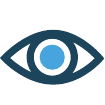}
    \fi 
    \ifdefined\aereproduced
      \includegraphics[width=12mm,height=12mm]{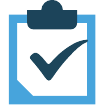}
    \fi
  }
  \fancyfoot[C]{}
}
\begin{document}
\maketitle

\ifdefined\hpcacameraready 
  \thispagestyle{camerareadyfirstpage}
  \pagestyle{empty}
\else
  \thispagestyle{plain}
  \pagestyle{plain}
\fi

\newcommand{\hpcaheight}{0mm}
\ifdefined\eaopen
\renewcommand{\hpcaheight}{12mm}
\fi

\raggedbottom
\setlength{\textfloatsep}{12pt plus 2pt minus 2pt}
\setlength{\dbltextfloatsep}{12pt plus 2pt minus 2pt}


\begin{abstract}

GPU graph-based ANNS exposes abundant parallelism in neighbor expansion
and distance computation, but its per-query search loop is often limited by
stateful candidate management.  Generated candidates must claim query-local
visited state, and promising candidates must update an ordered frontier that
controls future expansion.  These two paths introduce frequent serialization
bottlenecks that conventional distance-centric GPU parallelism cannot solve.

We present \ours{}, a CTA-local warp-sharded candidate-flow architecture that
applies flow control before visited claiming and distributes the surviving
work across independent state paths owned by warp shards and lanes.
FlowShard performs warp-parallel flow-control testing, balanced
exact-distance evaluation, and shard-local frontier maintenance within one
query CTA.
Active and deferred windows turn one centralized ordered frontier into multiple short, staged insertion paths.
Across eight datasets on the RTX PRO 6000, FlowShard is up to \(6.6\times\)
faster than the better of CAGRA and Jasper at 0.98 recall, and \(2.7\times\)
faster in geometric mean for both \(k=10\) and \(k=100\) over the datasets
on which FlowShard and a baseline both reach this recall. The A100 repeats the
high-recall gain with a \(2.5\times\) geometric mean for \(k=100\). Our code is
available at \url{https://github.com/KejingLu-810/flowshard}.

\end{abstract}

\section{Introduction}
\label{sec:introduction}

Approximate nearest-neighbor search (ANNS) is a fundamental primitive for
retrieval-augmented generation, image retrieval, and recommendation. Because
these applications require searching large memory-resident indexes and
evaluating many high-dimensional distances, GPUs have become an increasingly
attractive platform for ANNS. Among existing ANNS methods, graph-based search
has emerged as a dominant approach because of its strong empirical trade-off
between search accuracy and latency. Recent GPU methods such as
CAGRA~\cite{ootomo2023cagra}, Jasper~\cite{mccoy2026jasper}, and
Tagore~\cite{li2025tagore} demonstrate that graph-based ANNS can be efficiently
migrated to GPUs, including distance evaluation, graph construction, graph
traversal, and dynamic graph-index operations.

Much of the optimization effort in GPU graph-based ANNS has focused on
accelerating distance computation, for example by exposing more parallel lanes
for dot products, reducing vector traffic, and regularizing neighbor-block
accesses. These optimizations are necessary for high throughput, but they do
little to alleviate the search-state dependencies surrounding distance
computation. Graph-based ANNS performs an irregular, data-dependent traversal:
a query repeatedly selects frontier vertices, expands their neighbors, filters
duplicates, evaluates distances, and updates the frontier that determines the
next expansion. At high recall, this loop exposes two serialization
bottlenecks outside vector arithmetic.

\phantomsection\label{par:visited-bottleneck}
The first bottleneck is \emph{visited-claim serialization}. Each generated
neighbor must consult query-local visited state before proceeding because
different expanded vertices may produce the same neighbor. Newly discovered
vertices claim this state using atomic updates. \rev{For each candidate,
hashing, slot inspection, atomic claiming, and any subsequent probe form an
address-dependent chain, in which each step depends on the preceding result.
Claims of different candidates can overlap, but every candidate must
complete its own chain before exact-distance evaluation. The cost of this
path therefore grows with the number of candidates that reach the visited
state.}

The second bottleneck is \emph{ordered-frontier serialization}. Distance
computation can be distributed across lanes, but useful candidates eventually
reconverge into an ordered query frontier. In a centralized ordered frontier, each
qualifying candidate must be incorporated based on the frontier's
ordering, and each update changes the ordered state observed by subsequent
candidates. A stream of parallel distance results is therefore converted into
a short but frequent serial insertion path. 

These bottlenecks are coupled because they lie on the same candidate-processing
loop. Reducing visited-claim pressure exposes frontier maintenance as the next
serial limiter, while accelerating frontier insertion alone leaves the raw
candidate stream to generate excessive visited-state probes and atomic
claims. Addressing either path in isolation therefore shifts the limiting point
along the pipeline instead of removing it
(Sec.~\ref{sec:eval-profiling}). Both paths must be restructured together.

To solve this problem, we present FlowShard, a CTA-local warp-sharded candidate-flow
architecture for GPU graph-based search, \rev{where CTA-local means that each
query's search state and coordination stay within one cooperative thread
array (CTA), a GPU thread block.} FlowShard reorganizes candidate
management around the two mutable-state boundaries of the search loop.
A warp-parallel flow-control stage limits candidates before
visited claiming. Successful claims are compacted and striped across
warp shards for balanced exact-distance evaluation. Results passing the
frontier-retention test update shard-local frontiers, where lane-owned
micro-frontiers split each shard's insertions into short independent sequences.

FlowShard's central design principle is to match mutable-state scope
to its semantic requirement. Duplicate suppression remains query-wide
because different warp shards may encounter the same vertex, whereas
ordering is maintained only within the state path that will later
consume the candidate. The architecture therefore preserves query-wide
visibility where uniqueness requires it without imposing global
ordering on every retained result. Flow control shapes the stream
before visited mutation, redistribution balances successful claims, and
frontier state stays partitioned through insertion and subsequent expansion.
The two bottlenecks arise from different state scopes, and the design therefore
uses one shared uniqueness domain and multiple independently owned
ordering domains.

\phantomsection\label{par:cta-comparison}
Each FlowShard query remains within one CTA by default and is
cooperatively executed by multiple warp shards. CAGRA's multi-CTA mode
obtains additional per-query parallelism across CTAs, whereas FlowShard
decomposes the state-update path within each CTA. The two levels are
complementary: several CTAs can cooperate on one query while each CTA keeps
its warp-sharded state (Sec.~\ref{sec:eval-query-batch}).

Our contributions are summarized as follows.

(1) We characterize two stateful serialization bottlenecks in GPU graph-based
search: atomic and address-dependent visited claiming, and centralized
ordered-frontier maintenance. We connect them to distinct hardware effects, including amplified
L2 atomic traffic, increased long-scoreboard stalls, and reduced
scheduler-visible warp parallelism.

(2) We propose FlowShard, a CTA-local candidate-flow architecture that preserves
partitioned execution across the complete mutable-state path. Flow control before visited claiming
bounds candidate-state traffic, rank-striped routing balances exact-distance evaluation, and lane-owned micro-frontiers prevent exact-distance results from
reconverging into a centralized ordered frontier.

(3) We implement FlowShard and evaluate it on eight datasets and two GPU
architectures. Its gains over CAGRA and Jasper are largest at high recall.
Profiling shows that removing flow control amplifies visited-state atomic
traffic and long-latency dependency stalls, whereas removing warp sharding
reduces scheduler-visible parallelism.

\section{Bottleneck Characterization and Motivation}
\label{sec:background}

\subsection{GPU Graph-Search Execution}

GPU graph-based ANNS is typically implemented as a batched GPU kernel. The inputs are a set of query vectors, a GPU-resident graph, and search parameters such as the result size, frontier width, and expansion width. Each query maintains query-local state, including a visited structure and an ordered candidate frontier, and writes its result buffer when the search terminates. The kernel repeatedly advances this state over expansion epochs. For one query, a GPU search epoch usually expands multiple frontier vertices rather than only the single best vertex. The reason is architectural: expanding one vertex exposes only its neighbor list, which is often too little work to occupy a CTA. By selecting several unexpanded frontier entries in one epoch,
the kernel creates a larger batch of candidates. Warps or lane groups read multiple neighbor blocks to supply parallel exact-distance evaluation.

This batched expansion changes the shape of the search loop. At the beginning
of an epoch, the kernel selects a small set of unexpanded frontier entries from
the ordered buffer and marks them as expanded. It then reads the neighbor
blocks of the selected vertices and pools the generated neighbors into a
per-query candidate stream. Each candidate then attempts to claim the
query-local visited state. Already-claimed candidates are discarded, whereas
successfully claimed candidates are assigned to warps or lanes for exact-distance
evaluation.

Exact-distance evaluation is the stage that maps most naturally to the GPU.
Once a batch of successfully claimed candidates is available, lanes cooperate
to compute exact distances and compare the scores with the result thresholds
of current frontiers. Candidates that are not promising are discarded.
Candidates that survive must be inserted back into the query's ordered
frontier, where they may be selected later.

Although arithmetic is highly parallel, the surrounding stages operate on
mutable query state. They determine which candidates reach exact-distance
evaluation and which remain for expansion. Each epoch crosses two stateful boundaries:
query-wide visited claiming before exact-distance evaluation and
ordered-frontier maintenance afterward.

\begin{table*}[t]
\centering
\caption{Controlled GIST characterization on the RTX PRO 6000 at
\(k=100\), search budget \(ef=384\), and 128 queries. The centralized variant uses
an optimized CTA-wide batch merge. Ratios are normalized to FlowShard;
eligible warps are absolute.}
\label{tab:bottleneck-characterization}
\scriptsize
\renewcommand{\arraystretch}{1.08}
\begin{tabular*}{\textwidth}{@{\extracolsep{\fill}}lcccccc@{}}
\toprule
Design & Flow control & Warp sharding & Slowdown & L2 atomic amp. &
Long-scoreboard amp. & Eligible warps \\
\midrule
FlowShard & \checkmark & \checkmark & \(1.00\times\) & \(1.00\times\) & \(1.00\times\) & 0.160 \\
w/o flow control & -- & \checkmark & \(3.25\times\) & \(5.79\times\) & \(1.95\times\) & 0.120 \\
w/o warp sharding & \checkmark & -- & \(5.72\times\) & \(0.92\times\) & \(0.44\times\) & 0.070 \\
w/o both & -- & -- & \(13.17\times\) & \(5.75\times\) & \(2.95\times\) & 0.060 \\
\bottomrule
\end{tabular*}
\end{table*}

\subsection{Why Flow Control and Warp Sharding Must Coexist}
\label{sec:coexistence-motivation}

\rev{FlowShard divides each query CTA into warp shards of 32 lanes, each
owning local frontier state and updating it through its own
frontier-insertion path, an ordered update sequence that no other shard
modifies. A reference epoch is one iteration of the CTA search loop
described above.} Let \(A\) denote the mean number of candidates requiring
frontier insertion per reference epoch for the configuration under
consideration, and let \(s\) denote the number of independent warp-shard
frontier-insertion paths inside the CTA. Even with balanced assignment, the
expected maximum per-shard load is at least \(A/s\) before within-shard
subdivision. Without upstream flow control, \(A\) remains large, whereas
\(s\) is bounded by the CTA thread limit and local hardware resources.
Efficient execution must therefore reduce the stream that determines \(A\)
while exploiting the available \(s\): flow control acts on the former, and
warp sharding acts on the latter.

Under the default FlowShard configuration, FlowShard reduces \(A\) to
\(11.5\)--\(15.8\) candidates per reference epoch on average across datasets
with different scales and dimensions. With \(s=8\), each warp shard receives
roughly \(1.4\)--\(2.0\) insertions per reference epoch. The \(\tau=2\)
lane-owned micro-frontiers within each shard further divide this local stream,
providing \(s\tau=16\) independently owned ordered insertion paths and capacity
for temporal variation and residual imbalance. This numerical match allows a
practical CTA configuration to absorb the frontier-insertion stream without
long insertion sequences.

\subsection{Controlled Characterization}
\label{sec:controlled-characterization}

Table~\ref{tab:bottleneck-characterization} isolates the two FlowShard
mechanisms under a fixed-budget GIST configuration. All designs use
the same graph and search budget. The \emph{w/o flow control}
variant retains FlowShard's shard-local frontier state, whereas
\emph{w/o warp sharding} replaces it with an optimized centralized batch
frontier. The fourth variant removes both mechanisms.

The results show that, without flow control, L2 atomic traffic increases by \(5.79\times\),
long-scoreboard stalls by \(1.95\times\), and kernel time by
\(3.25\times\).
These counters connect the larger visited-state stream to
long-latency dependencies along the visited-claim path.
Section~\ref{sec:eval-profiling} separates this cost from the additional
exact-distance work using volume-controlled experiments. On the other hand, removing warp sharding produces a different signature: L2 atomic traffic and
long-scoreboard stalls decrease, but eligible warps fall from 0.160 to 0.070
and execution slows by \(5.72\times\). The centralized batch frontier
therefore limits scheduler-visible progress even after upstream traffic is
reduced. Removing both mechanisms slows execution by \(13.17\times\),
combining the larger visited stream with centralized frontier maintenance.
The two mechanisms address distinct limits along the same candidate-state path.

\section{FlowShard Execution Architecture}
\label{sec:flowshard-execution-arc}

\begin{figure*}[t]
    \centering
    \includegraphics[width=\textwidth]
    {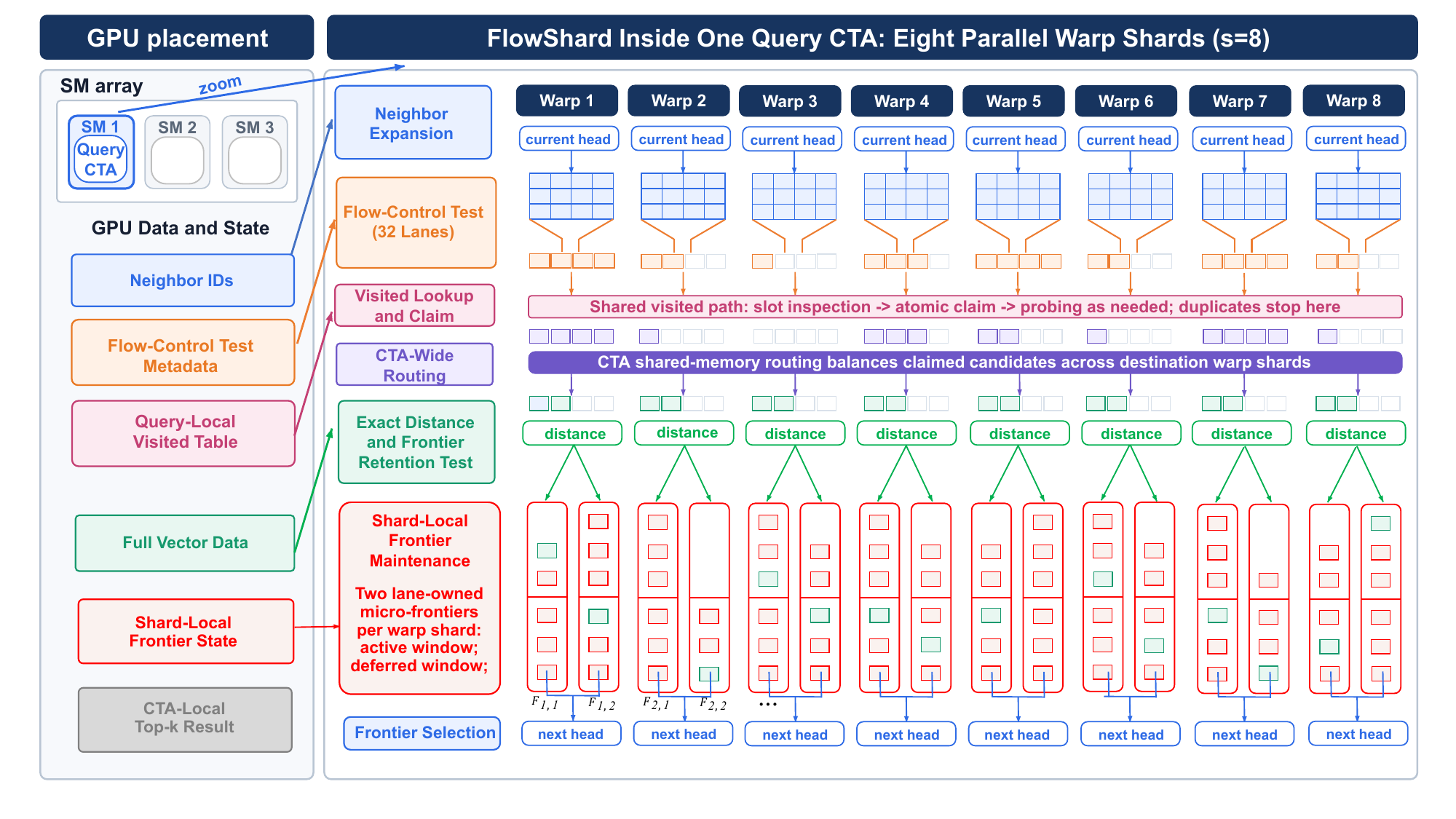}
    \par\nointerlineskip
    \caption{Microarchitectural mapping of FlowShard within one query CTA
    (see Sec.~\ref{sec:flowshard-execution-arc}). The illustrated example
    contains \(s=8\) warp shards. Each \(\candbox\) represents one candidate
    at the corresponding pipeline stage. Each warp shard \(W_i\) owns \(\tau=2\)
    micro-frontiers, \(F_{i,1}\) and \(F_{i,2}\), and each micro-frontier
    consists of an active window and a deferred window, each shown here with
    three candidate positions (\(m=3\)).}
    \label{fig:flowshard-hardware-mapping}
\end{figure*}

This section presents the FlowShard execution architecture, whose CTA-local
schedule is summarized in Algorithm~\ref{alg:flowshard-schedule} and whose
hardware mapping is illustrated in
Fig.~\ref{fig:flowshard-hardware-mapping}.

\subsection{Overview and Core Issues}

FlowShard organizes graph search around warp-level candidate flow. By default,
each query is processed by one CTA, which is divided into multiple warp shards. An epoch
begins by selecting expansion vertices from shard-local frontiers. Each warp
shard expands its vertex, reads the neighbor block, and
performs a warp-parallel flow-control test before candidates enter visited
claiming. Candidates that pass the flow-control test then claim query-local visited state and are
routed across destination warp shards for balanced exact-distance evaluation.
After exact-distance evaluation, candidates that pass the
frontier-retention test are placed in shard-local frontier
structures rather than a centralized ordered frontier. CTA-wide coordination is confined to candidate compaction, routed-work
handoff, epoch-level activity detection, refill coordination, and the final
top-\(k\) merge.

This design must satisfy two requirements. First, because flow control precedes
visited claiming, its test must be warp-parallel and substantially cheaper than
exact-distance evaluation; otherwise, it would merely add another stage to the
existing state-update path. Second, frontier insertion must be decomposed
aggressively. Table~\ref{tab:bottleneck-characterization} shows that a
centralized ordered frontier remains a severe limiter even after candidate flow
has been reduced. The insertion path must therefore be divided into short,
shard-local insertion streams that execute independently at warp or lane
granularity.

\begin{algorithm}[t]
\caption{\ours{} CTA-local epoch schedule}
\label{alg:flowshard-schedule}
\begin{algorithmic}[1]
\State initialize visited state, shard-local result state, and frontiers
\While{budget remains}
  \Statex \stagecoord\
    {\normalcolor\normalfont (Sec.~\ref{sec:frontier-selection})}
  \If{no active entry is expandable}
    \If{no deferred candidate remains}
      \State \textbf{break}
    \EndIf
     \State archive retired entries in shard-local result state
    \State refill active windows from deferred windows
  \EndIf

  \Statex \stageselection\
    {\normalcolor\normalfont (Sec.~\ref{sec:frontier-selection})}
  \State select one frontier head from each active warp shard

  \Statex \stageflow\
    {\normalcolor\normalfont (Sec.~\ref{sec:flow-control-mechanism})}
  \State scan neighbors and apply the flow-control test

  \Statex \stageclaim\
    {\normalcolor\normalfont (Sec.~\ref{sec:flow-control-mechanism})}
  \State claim flow-control survivors in visited state

  \Statex \stagecoord\
    {\normalcolor\normalfont (Sec.~\ref{sec:routed-exact-evaluation})}
  \State compact successful claims and stripe them across destination warp shards

  \Statex \stageexact\
    {\normalcolor\normalfont (Sec.~\ref{sec:routed-exact-evaluation})}
  \State compute exact distances in destination warp shards

  \Statex \stagefrontier\
    {\normalcolor\normalfont
    (Secs.~\ref{sec:warp-sharding}--\ref{sec:frontier-selection})}
  \State apply the frontier-retention test
  \State insert retained candidates into assigned micro-frontiers
  \State expose shard-local frontier heads for the next epoch
\EndWhile

\Statex \stagecoord\
  {\normalcolor\normalfont}
\State merge result state and residual frontiers into final top-\(k\)
\end{algorithmic}
\end{algorithm}

\subsection{Flow Control Before Visited Claiming}
\label{sec:flow-control-mechanism}

In each epoch, each active warp shard \(W_i\) selects one shard-local frontier
head for expansion and scans its outgoing neighbor block. A conventional GPU
graph-search pipeline forwards every generated neighbor directly to visited
claiming and exact-distance evaluation. FlowShard instead applies a lightweight
flow-control test within the source warp shard before the candidate reaches
query-local state.

The neighbors of the source vertex \(u\) currently expanded by \(W_i\) are
partitioned across its 32 lanes, with each lane applying the lightweight
flow-control test to one or more neighbor candidates. The tests,
\rev{whose projection width \(L\) is much smaller than the data dimension},
are independent across candidates, require \(O(L)\) compact-code operations,
and move substantially less data than exact-distance evaluation.
\phantomsection\label{par:admission-test}
\rev{This architectural stage can use any suitable statistical admission test.}
FlowShard instantiates this flow-control stage using a warp-parallel adaptation of the projection test
in~\cite{lu2025kernel}. Using the metadata associated with edge \((u,v)\),
compact random-projection statistics estimate the query-to-candidate distance,
denoted by \(\widehat{\Delta}^{(u)}_q(v)\). Candidate \(v\) passes the flow-control test when
\(\widehat{\Delta}^{(u)}_q(v) \leq T_i\), where \(T_i\) is the largest exact
distance among valid entries in the active windows of source shard \(i\),
equivalently the largest tail among its nonempty micro-frontiers. If the shard
has no valid active entry, \(T_i=+\infty\). Thus, an incompletely filled
micro-frontier does not independently make the threshold infinite.

The query-side projection is prepared once per query, while packed 4-bit
projection codes and BF16 correction terms are stored in adjacency order.
Each edge stores
\(L/2\) code bytes and either two BF16 correction terms for cosine distance or
three for the Euclidean distance. The resulting metadata footprint is
therefore \((L/2)+4\) bytes per edge for cosine distance and \((L/2)+6\) bytes per
edge for the Euclidean distance.

Each lane evaluates the flow-control test before any visited-state access.
Candidates rejected by the test leave the visited state unchanged and may be
reconsidered if encountered again, whereas candidates that pass the test
proceed to visited claiming and CTA-local routing. If an epoch generates
\(N\) raw candidates, approximately \(\alpha N\) pass the test, where
\(\alpha\) is the measured flow-control pass rate.

Flow control therefore reduces both visited-state accesses and exact-distance evaluations. Because different warp shards produce different numbers
of flow-control survivors and encounter different visited-claim outcomes, their visited
claims complete at different times. While one shard waits on visited-state
dependencies, other shards can continue advancing newly claimed work toward
exact-distance evaluation.

This mechanism also matches the fixed-degree configurations commonly used in
GPU graph indexes. For graph out-degree \(D\in\{32,64,128\}\), a source warp shard scans one neighbor
block in an integer number of warp rounds, with each lane testing one edge in
each warp round. Flow control tests a full warp workload and reduces the stream
reaching visited claiming and exact-distance evaluation.

\subsection{Routed Exact-Distance Evaluation}
\label{sec:routed-exact-evaluation}

After visited claiming, each source warp shard produces a sparse
and irregular set of exact-distance requests. FlowShard does not bind these
requests to their source warp shard. Source ownership preserves locality,
but can create severe load skew because graph neighborhoods, flow-control
outcomes, and visited-claim results vary across expanded vertices. FlowShard instead performs CTA-local balanced routing. A CTA-local atomic
append assigns each successful claim a compacted rank \(h\). FlowShard then
uses rank-striped routing, with $\operatorname{dst}(h)=1+((h-1)\bmod s)$. Thus, destination exact-distance workloads differ by at most one candidate. The append is the
compaction operation required to collect successful claims, and destination
selection requires no additional per-candidate atomic counter or centralized
round-robin state.

Each destination warp shard evaluates exact distances for its assigned candidates
and forwards candidates that pass the frontier-retention test to its
frontier-maintenance path. The
exact-distance evaluation stage operates on a thinned and count-balanced stream.
While one destination warp shard waits on memory or shard-local frontier maintenance, other
shards can continue exact-distance evaluation or frontier insertion, exposing independent warp-level
work to the SM scheduler.

\subsection{Warp Sharding}
\label{sec:warp-sharding}

After exact-distance evaluation, each destination warp shard receives a small,
possibly irregular batch of candidates with computed exact distances. A
centralized design would insert all retained candidates into one CTA-local
ordered frontier, forcing the parallel exact-distance results to reconverge
into a single insertion stream. FlowShard instead partitions frontier maintenance
at two levels: first across warp shards, and then within each shard across
multiple micro-frontiers.

For each warp shard \(i\), FlowShard maintains
\(F_{i,1},\ldots,F_{i,\tau}\), where each \(F_{i,j}\) is a small
micro-frontier with a designated owner lane. Candidates routed to shard \(i\)
are deterministically striped across its \(\tau\) micro-frontiers, and a
candidate assigned to \(F_{i,j}\) modifies only the state of \(F_{i,j}\).
Consequently, if \(A_i\) candidates arrive at shard \(i\), the insertion path
is determined by the most heavily loaded micro-frontier rather than by a single
ordered insertion sequence of length \(A_i\). The number of micro-frontiers
\(\tau\) is kept small because each additional frontier increases register and
shared-memory state.

Each micro-frontier separates frequently accessed ordered state from buffered candidate state. Its active and deferred windows each contain \(m\) entries. The active window is a short ordered list for expansion selection. After exact-distance evaluation, a candidate passes the frontier-retention test if it can be kept in either window. If the active window has space, a retained candidate is inserted directly. Otherwise, it satisfies the active-window insertion condition only if its distance is better than the current active-tail distance; the displaced tail entry is then offered to the deferred window. A retained candidate that does not satisfy the active-window insertion condition is offered to the deferred window. The deferred window is maintained in distance order; when full, a candidate is retained only if it is better than the deferred-tail distance.

Because the flow-control test uses a shard-level active threshold, some flow-control survivors may not satisfy the active-window insertion condition of their assigned micro-frontier but may still be retained in the deferred window and become useful after the current active entries are expanded. The deferred window retains such candidates for later refill while keeping them off the frequently accessed active-window path. This active--deferred split preserves useful candidates while shortening the critical path of frontier maintenance.

\subsection{Frontier Maintenance}
\label{sec:frontier-selection}

The shard-local frontier state must provide expansion vertices without reconstructing a
CTA-wide priority queue at every epoch. Each active warp shard therefore
selects its next expansion vertex independently from its own micro-frontiers.
Each \(F_{i,j}\) exposes its best unexpanded entry in the active window. Let
\(\mathcal{J}_i=\{j\in\{1,\ldots,\tau\}:\operatorname{head}(F_{i,j})\text{ exists}\}\).
For \(\mathcal{J}_i\neq\emptyset\), warp shard \(i\) selects
\begin{equation}
j_i^\star=\argmin_{j\in\mathcal{J}_i}\Delta_q\!\left(\operatorname{head}(F_{i,j})\right),\quad v_i=\operatorname{head}(F_{i,j_i^\star}),
\label{eq:frontier-head-selection}
\end{equation}
where \(\Delta_q\) denotes the exact distance to query \(q\). The selected
entry is marked as expanded and becomes the next
vertex to be processed. A shard with \(\mathcal{J}_i=\emptyset\) remains
inactive.

Refill occurs at an epoch boundary when no active window in the CTA exposes
an expandable entry. Before refill, each micro-frontier folds the valid entries
of its exhausted active window into a bounded local result list, retaining its
best retired candidates. It then moves its deferred entries into a new active
window and initializes an empty deferred window for subsequent insertions.
A shard can remain temporarily inactive while others expose active work,
keeping refill separate from epoch selection and frontier maintenance.

If no deferred candidate remains, the search terminates. A final CTA-wide
merge combines the local result lists with candidates still retained in the
active and deferred windows to produce the final top-\(k\). Insertion and expansion consequently operate on the same partitioned state:
candidates are inserted into shard-local micro-frontiers, and later expansion
vertices are selected directly from those micro-frontiers. FlowShard therefore
avoids locally inserting candidates only to merge them into a global frontier
before every expansion step.

\section{Microarchitectural Mapping and Kernel Configuration}
\label{sec:mapping-config}

This section maps the preceding execution stages to GPU storage and ownership.
Table~\ref{tab:microarch-mapping} summarizes where each principal structure is
placed and which execution units access it.

\begin{table}[t]
\centering
\scriptsize
\setlength{\tabcolsep}{2.5pt}
\caption{FlowShard state layout and access scope.}
\label{tab:microarch-mapping}
\resizebox{\columnwidth}{!}{
\begin{tabular}{lll}
\toprule
State & Layout & Access scope \\
\midrule
Neighbor IDs
    & Global memory, contiguous by source
    & Source warp shard, read-only \\
Flow-control metadata
    & Global memory, edge-aligned
    & Source warp shard, read-only \\
Full vectors
    & Global memory, node-indexed
    & Destination warp shard, read-only \\
Visited table
    & Global memory, query-private
    & All warp shards, atomic claim \\
Routing slots
    & Shared memory, epoch-local
    & CTA-wide append and handoff\\
Active/deferred windows
    & Shared memory, disjoint per micro-frontier
    & One owner lane \\
Head/status metadata
    & Shared memory, per micro-frontier
    & Owner-lane update, shard-local read \\
Activity flags
    & Shared memory, CTA-local
    & Epoch-boundary collective \\
Local result lists
    & Shared memory, disjoint per micro-frontier
    & Owner-lane update; final CTA merge \\
\bottomrule
\end{tabular}}
\end{table}

The first three rows of Table~\ref{tab:microarch-mapping} are read-only index
structures. Neighbor IDs are stored in contiguous adjacency blocks, and
flow-control metadata follows the same edge order, allowing a source lane to address
both records with the same edge offset. Full vectors reside in a node-indexed
array, and destination warp shards fetch them only for exact-distance evaluation.

The visited table, in contrast, is updated during search. Although each query
has a private visited region, every warp shard in its CTA may discover the same
vertex. The table must therefore be visible to all shards. \rev{Its size grows with
the search budget beyond the shared memory left by the frontier and routing
state. The table therefore resides in global memory.} Successful claims are resolved
through global-memory atomics for duplicate suppression. It is the only mutable
per-query structure on the candidate path that requires global-memory
visibility.

The remaining working state stays in the shared memory of the query CTA.
Routing slots hold the compacted successful-claim stream for cross-shard
handoff, and the compacted rank \(h\) assigned in
Sec.~\ref{sec:routed-exact-evaluation} determines the destination warp shard.
Each active/deferred-window pair occupies a disjoint region that only its owner
lane updates, while the other lanes of the shard read the exposed heads during
selection.

This mapping also fixes the kernel shape. With \(s\) warp shards and \(\tau\)
micro-frontiers per shard, a query CTA contains \(32s\) threads and \(s\tau\)
independently owned frontier-insertion paths. Each micro-frontier holds \(m\)
entries in its active window and \(m\) in its deferred window. Unless otherwise
stated, FlowShard uses \(s=8\), \(\tau=2\), and \(m=16\), which gives a
256-thread CTA with 16 micro-frontiers and 256 active-window and 256
deferred-window positions per query.

\section{Architectural Analysis}
\label{sec:analysis}

\subsection{Parallelism Parameter Model}
\label{sec:analysis-parameter-prediction}

Let \(D\) denote the graph out-degree and \(\alpha\) the flow-control pass rate.
For a fixed reference epoch under the default calibration configuration in
Sec.~\ref{sec:mapping-config}, let \(X_\alpha(D)\) denote the mean number of
candidates that pass flow control and successfully claim visited state,
thereby requiring exact-distance evaluation. Let \(Y_\alpha(D)=A\) denote the
mean number of candidates that pass the frontier-retention test and require
frontier insertion. Both counts come from one calibration run per dataset at a
fixed recall regime and search budget, and they stay constant across the
candidate values of \(s\) and \(\tau\). We first model shard parallelism from the
exact-distance-ready work exposed before rank-striped routing. Because
flow-control outcomes, duplicate encounters, and claim completion are
data-dependent, the \(X\) candidates newly claimed in a reference epoch are
spread unevenly across the \(s\) source shards. We approximate this occupancy
with an exchangeable occupancy model. The expected number of nonempty
exact-distance-ready source queues is
\begin{equation}
\overline U(s,X)=
s\!\left(1-\left(1-\frac{1}{s}\right)^X\right),
\label{eq:ready-occupancy}
\end{equation}
and the expected maximum exact-distance-ready source-queue length is
approximated by the Poissonized order statistic
\begin{equation}
\overline I(s,X)
\simeq
\sum_{\ell \ge 1}
\left[
1-
F_{\mathrm{Poisson}(X/s)}(\ell-1)^s
\right],
\label{eq:ready-max-load}
\end{equation}
where \(F_{\mathrm{Poisson}(\lambda)}\) is the cumulative distribution
function of a Poisson random variable with mean \(\lambda\). The ratio
\(\overline U/\overline I\) estimates exposed source-side concurrency relative
to completion depth.

Parameter analysis has two stages. The first holds the frontier parameters at
their defaults \(\tau_0=2\) and \(m_0=16\) and compares shard counts
using the resident-throughput score
\begin{equation}
\Phi(s,D)=
N_{\mathrm{res}}(s,\tau_0,m_0)
\frac{\overline U(s,X_\alpha(D))}
     {\overline I(s,X_\alpha(D))}.
\label{eq:shard-score}
\end{equation}
For \(s\in\{2,4,8,16,32\}\), a larger \(\Phi(s,D)\) indicates a better
balance of concurrency and residency. Ties favor the smaller \(s\). The resident CTA
count is
\begin{equation}
N_{\mathrm{res}}(s,\tau,m)
=\min\{
N_S,\,N_R,\,N_T,\,N_{\mathrm{CTA}}^{\max}\},
\label{eq:resident-ctas}
\end{equation}
where \(N_S\), \(N_R\), and \(N_T\) are the residency limits imposed by
shared memory, registers, and threads, and \(N_{\mathrm{CTA}}^{\max}\) is the
architectural CTA limit per SM. Too few shards leave long source-side ready
queues, whereas too many increase partitioned frontier state and reduce
residency.

The second stage keeps \(m=m_0\) and examines \(\tau\) using the frontier-insertion
stream \(Y_\alpha(D)\) rather than the larger exact-distance stream
\(X_\alpha(D)\). With \(s\tau\) independent insertion paths and balanced
offered load, the insertion depth is
\begin{equation}
Q_{\mathrm{ins}}(s,\tau,D)=
\left\lceil
\frac{Y_\alpha(D)}{s\tau}
\right\rceil .
\label{eq:insertion-waves}
\end{equation}
Increasing \(\tau\) reduces the insertions serialized on each ordered
micro-frontier, but increases frontier state, refill work, and resource usage.
For \(\tau\in\{1,2,4\}\), the model favors the smallest value satisfying
\(Q_{\mathrm{ins}}=1\) among those that preserve the maximum
\(N_{\mathrm{res}}(s,\tau,m_0)\) over this set.

\subsection{Progress Preservation and Load Balance}
\label{sec:analysis-progress-balance}

We next examine whether candidate partitioning preserves search progress.
Each successfully claimed candidate is assigned to exactly one destination
shard, evaluated once, and, if retained, inserted into exactly one
micro-frontier. Thus, routing introduces neither duplication nor candidate loss.

Frontier selection also preserves progress. Each micro-frontier exposes the
best unexpanded entry in its active window, and each active warp shard selects
the best exposed head among its \(\tau\) micro-frontiers. The globally best
exposed candidate is therefore selected by the shard that owns it, although
other selections may differ from a centralized top-\(s\) expansion. Every
retained unexpanded entry is stored in an active or deferred window. Active
entries become exposed as better entries in the same micro-frontier are
expanded, and deferred entries are promoted at the next CTA-wide refill. Thus,
apart from budget exhaustion or eviction by insertions, partitioning may change
the expansion order but does not strand an entry solely because of its
micro-frontier assignment.

\rev{We model the quality of shard heads under the uniform-partition
approximation induced by score-oblivious routing. Let \(\rho_i\) be the
zero-based centralized rank of the head exposed by shard \(i\), counting
better candidates eligible for expansion. Then
\(\Pr[\rho_i\ge r]=(1-1/s)^r\), yielding \(\mathbb{E}[\rho_i]=s-1\) and
\(\Pr[\rho_i<s]=1-(1-1/s)^s\approx1-e^{-1}\). A shard head remains on the
expected rank scale of the centralized top-\(s\) region.}

The same approximation characterizes load balance. With \(X=X_\alpha(D)\) and
\(Y=Y_\alpha(D)\), each source shard exposes pre-routing load
\(\mathbb{E}[X_i]=X/s\), and each of the \(s\tau\) micro-frontiers receives
insertion load \(\mathbb{E}[Y_{i,j}]=Y/(s\tau)\). Finite candidate batches and
data-dependent flow-control and claim outcomes make source loads uneven before
redistribution, and \(\overline I(s,X)\) captures the resulting completion
depth. Rank-striped routing then balances destination exact-distance work to
within one candidate, and Eq.~\eqref{eq:insertion-waves} captures the
insertion depth.

\section{Evaluation}

We evaluate FlowShard on an NVIDIA RTX PRO 6000 Blackwell Workstation
Edition GPU with 96~GB of GDDR7 memory and an NVIDIA A100 SXM4 with 80~GB
of HBM2e, both running Ubuntu 22.04. Unless otherwise stated, results are
measured on the RTX PRO 6000. The A100 repeats the search and memory
evaluation on Ampere\rev{, while hardware-counter characterization uses
Blackwell}. \rev{We measure search throughput in queries per second (QPS).}

\subsection{Experimental Setup}
\label{sec:eval-setup}

\subsubsection{Datasets and Precision}
Table~\ref{tab:datasets} summarizes the eight datasets, and DEEP100M uses the
official 1,000 queries and exact truth. \rev{All methods store raw base and
query vectors in FP32 and use the same raw-vector truth.} 
FlowShard uses FP32 distance accumulation and compact codes only for admission.
CAGRA uses its native FP32 path, while Jasper retains FP32 vectors alongside
its RaBitQ codes.

\begin{table}[t]
\centering
\caption{Datasets used in the evaluation.}
\label{tab:datasets}
\small
\setlength{\tabcolsep}{3.5pt}
\begin{tabular}{@{}lrrrr@{}}
\toprule
Dataset & Base vectors & Dimension & Queries & Metric \\
\midrule
DBpedia-1536 & 999,000 & 1536 & 1,000 & Cosine \\
DBpedia-3072 & 999,000 & 3072 & 1,000 & Cosine \\
GIST & 1,000,000 & 960 & 1,000 & Euclidean \\
GloVe & 1,183,514 & 200 & 1,000 & Cosine \\
Tiny5M & 5,000,000 & 384 & 1,000 & Euclidean \\
MSMARCO & 9,999,000 & 1024 & 1,000 & Cosine \\
AmazonBooks & 15,928,208 & 384 & 1,000 & Cosine \\
DEEP100M & 100,000,000 & 96 & 1,000 & Cosine \\
\bottomrule
\end{tabular}
\end{table}

\begin{table}[t]
\centering
\caption{Maximum measured recall (\%) on the RTX PRO 6000 within the stated
search ranges, as (FlowShard, CAGRA, Jasper).}
\label{tab:max-recall}
\footnotesize
\setlength{\tabcolsep}{2pt}
\begin{tabular*}{\columnwidth}{@{\extracolsep{\fill}}lcc@{}}
\toprule
Dataset & \(k=10\) & \(k=100\) \\
\midrule
DBpedia-1536 & (99.90, 99.91, 99.29) & (99.87, 99.80, 99.20) \\
DBpedia-3072 & (99.89, 99.85, 99.33) & (99.84, 99.77, 99.15) \\
GIST & (99.94, 99.97, 98.04) & (99.99, 99.97, 95.69) \\
GloVe & (99.97, 99.98, 89.31) & (99.81, 99.91, 83.60) \\
Tiny5M & (99.61, 99.59, 94.04) & (99.69, 99.63, 89.51) \\
MSMARCO & (99.95, 99.98, 97.42) & (99.94, 99.94, 95.12) \\
AmazonBooks & (92.26, 92.58, 85.00) & (94.64, 94.74, 84.14) \\
DEEP100M & (99.81, 99.85, 98.52) & (99.81, 99.97, 97.23) \\
\bottomrule
\end{tabular*}
\end{table}

\subsubsection{Methods and Search Ranges}
We compare FlowShard with CAGRA and Jasper using the following configurations.

\phantomsection\label{par:cagra-degree}

CAGRA uses cuVS 26.6\rev{, with its single-CTA, multi-CTA, and auto modes
swept to obtain their joint best QPS--recall frontier}. Its intermediate
top-\(k\) buffer spans 16--512 for \(k=10\) and 104--512 for \(k=100\), and
its search width spans 1--64, with extensions to 128 on DEEP100M
\rev{and to 512 on GloVe and AmazonBooks}. On both GPUs, CAGRA constructs an intermediate graph of degree 128
and prunes it to a final degree of 64. \rev{In our preliminary experiments, across eight datasets, CAGRA degrees 96 and 128 yield 19\% and 41\%
lower geometric-mean QPS than degree 64 at jointly reachable recall targets
0.90, 0.95, and 0.98 for \(k=10/100\), whereas degree 32 limits attainable
high recall. We therefore retain the official cuVS default, degree 64.
CAGRA's memory is relatively insensitive to degree on high-dimensional
datasets, where FP32 vectors dominate storage.} \rev{On A100, CAGRA builds its DEEP100M graph from host-resident input to avoid
running out of temporary memory and then searches it from GPU memory.}

Jasper uses the public GitHub implementation with a degree-64 Vamana graph,
build-list size 64, and 4-bit RaBitQ codes (8-bit on
GloVe)\rev{, fixed at the authors' configuration}. On its RaBitQ path, we
sweep 62 beam widths over 104--960 and add 13 widths down to 16 for \(k=10\).
On its exact path, we sweep widths in powers of two up to 512. The reported
envelope combines both paths, using median timings over five process
repetitions per width.

FlowShard uses the same graph as CAGRA on the seven smaller datasets. On DEEP100M, FlowShard instead uses degree 32. For parameters, we fix \(s=8\), \(\tau=2\), and \(m=16\), sweep the per-query search budget \(ef\) from 16 to
4096 (16384 on GloVe for default FlowShard and its ablations), and use register caps of 72 on Blackwell and 48 on Ampere.
\rev{Here, \(ef\) controls the search budget through the permitted
active-window refills.}
\phantomsection\label{par:projection-defaults}
\rev{Its default projection widths are \(L=96\) for GIST and both DBpedia
datasets, 64 for MSMARCO, 32 for GloVe, Tiny5M, and AmazonBooks, and 16 for
DEEP100M (8 on A100). The lower-memory curves instead use degree 32, with
\(L=32\) for both DBpedia datasets, 16 for GIST, Tiny5M, and MSMARCO, and 8
for GloVe, AmazonBooks, and DEEP100M.}

These experiments use CUDA 13.0 with driver 580.178.04 on Blackwell and
CUDA 13.2 with driver 595.71.05 on A100, with CuPy 14.1.1 and Python 3.12. FlowShard uses
NVRTC, and Jasper uses GCC 11.4 with NVCC. FlowShard and CAGRA report median
synchronized search times over five runs after a warm-up launch.
FlowShard timing includes query projection and search kernels.
Jasper uses the implementation's search timer.
\phantomsection\label{par:timing-boundaries}Build times \rev{include uploading
input data to the GPU and graph construction. FlowShard's build time also
includes preparing its graph layout and flow control metadata.}

\begin{figure*}[!t]
\centering
\includegraphics[width=\textwidth]{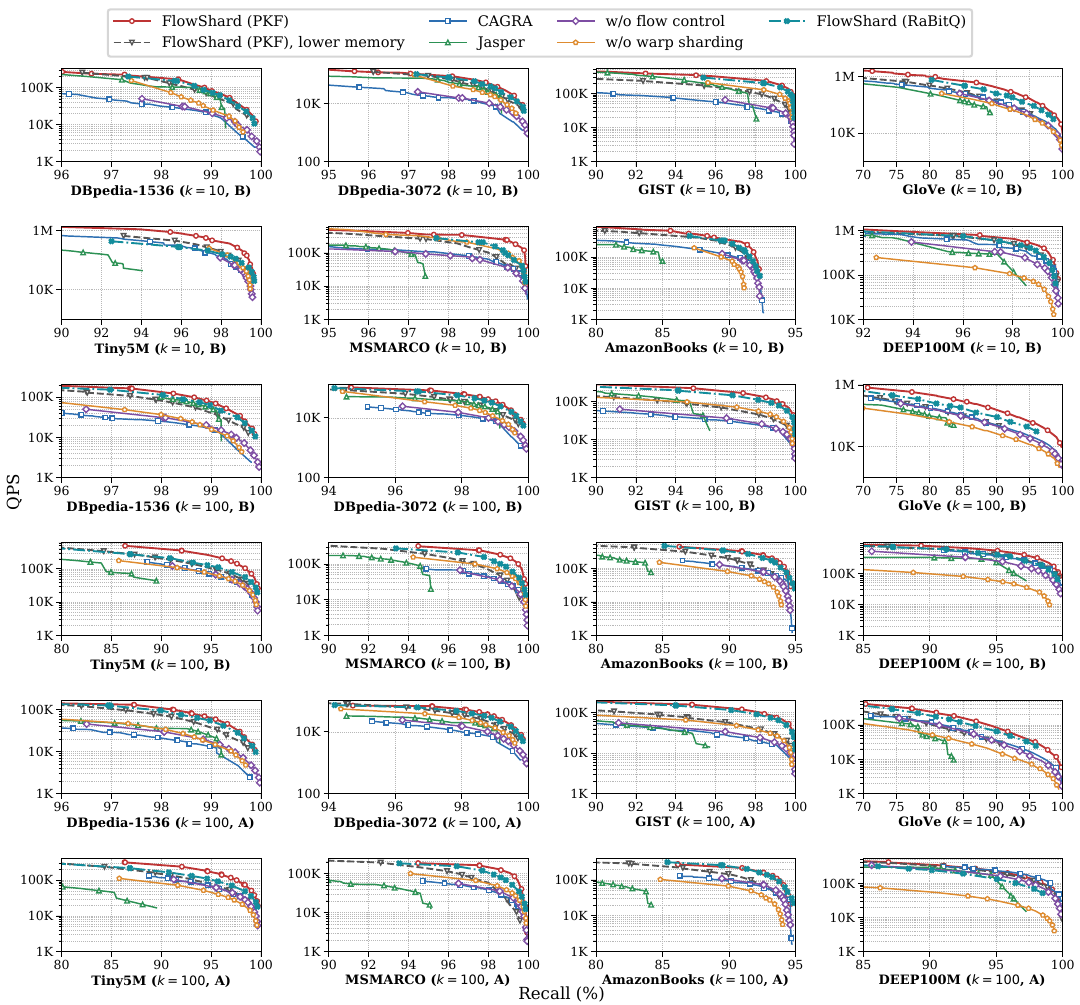}
\par\nointerlineskip
\caption{QPS versus recall across eight datasets on Blackwell (B),
\(k=10\) and \(k=100\), and A100 (A), \(k=100\).
Each curve fixes its index and sweeps search-time parameters.
Gray dashed curves show lower-memory FlowShard, with configurations
specified in Sec.~\ref{sec:eval-setup}.
Cyan dash-dotted curves show FlowShard (RaBitQ), using a degree-16 graph for
A100 DEEP100M.
On A100 DEEP100M, both FlowShard (PKF) curves use \(D=32\) and \(L=8\),
and the dashed curve uses a smaller visited table.}
\label{fig:qps-recall}
\end{figure*}

\phantomsection\label{par:recall-def}
For matched-recall comparisons, we interpolate QPS logarithmically between
adjacent non-dominated points. \rev{If a curve's fastest point already exceeds
the target recall, we use that point.} \rev{A dataset is \emph{comparable} when
FlowShard and at least one baseline reach the target. Geometric means use
only these datasets and the better baseline at that target.
Table~\ref{tab:max-recall} reports maximum recall.} Thus, AmazonBooks is
excluded at 0.95 recall and above.
Comparisons use mean recall over repeated runs.
\rev{For default FlowShard at recall \(\ge 0.90\), the maximum recall spread
is 0.0054 and median timing coefficients of variation are 0.3\%--0.9\%.}
\subsection{End-to-End Search Performance}
\label{sec:qps-recall}

Figure~\ref{fig:qps-recall} compares QPS--recall performance on both GPUs.
\phantomsection\label{par:rabitq-admission}%
\rev{The default version, labeled FlowShard (PKF), uses the Probabilistic
Kernel Function (PKF) test of~\cite{lu2025kernel}. FlowShard refers to this
version unless noted otherwise. FlowShard (RaBitQ) replaces the test with
RaBitQ sign-code estimates while retaining flow control and warp sharding.}

For FlowShard (PKF), geometric-mean speedups on Blackwell at 0.95 recall over the
better of CAGRA and Jasper are \(1.9\times\) and \(2.8\times\) for
\(k=10\) and \(k=100\) across seven comparable datasets.
\rev{At 0.98 recall, the geometric mean is \(2.7\times\) for both
result sizes across seven datasets,
with a maximum of \(6.6\times\).
At 0.99 recall, both means reach \(2.9\times\) over seven datasets.}
The advantage also extends to Ampere, where the \(k=100\) means are
\(2.2\times\), \(2.3\times\), and \(2.5\times\) at recall 0.90,
0.95, and 0.98 over eight, seven, and seven comparable datasets.
\rev{At these targets, FlowShard leads on the comparable smaller datasets}, with DEEP100M
discussed in Sec.~\ref{sec:index-size-and-indexing-time}.

\phantomsection\label{par:low-budget}
At small search budgets, however, flow control, routing, and frontier
bookkeeping can cost more than they save. \rev{On Blackwell at \(k=10\), the interpolated
curves favor Jasper on GIST at recall 0.66--0.72 and 0.87--0.89
and on DEEP100M at 0.81--0.85, below the ranges plotted in
Fig.~\ref{fig:qps-recall}. The other six datasets show no crossover
below 0.95 within their jointly reachable measured ranges.
At \(k=100\), FlowShard leads across the comparable Blackwell ranges.}

\phantomsection\label{par:power}
\rev{The throughput gains also improve QPS per watt, computed from mean board
power sampled every 100~ms during repeated searches.
With recall no lower than CAGRA's, FlowShard
achieves \(1.3\times\)--\(5.2\times\) higher QPS per watt at paired \(k=100\)
points near 0.98 recall, jointly reached on seven datasets excluding
AmazonBooks.}

\subsection{Build Time and GPU Memory Usage}
\label{sec:index-size-and-indexing-time}

We next examine the resources required for these gains.
Construction times in Table~\ref{tab:resource-overhead} include transfers,
FP32 vector preparation, and FlowShard's GPU-parallel metadata generation.
FlowShard's geometric-mean time is \(1.1\times\) CAGRA's.
\rev{Its DEEP100M graph is pruned from intermediate degree 128 to final
 degree 32.}

\begin{table}[t]
\centering
\caption{Index construction time (s) on the RTX PRO 6000.}
\label{tab:resource-overhead}
\scriptsize
\setlength{\tabcolsep}{2pt}
\begin{tabular*}{\columnwidth}{@{\extracolsep{\fill}}lrrr@{}}
\toprule
Dataset & CAGRA & Jasper & FlowShard \\
\midrule
DBpedia-1536 & 6.6 & 37.9 & 7.4 \\
DBpedia-3072 & 13.8 & 74.6 & 15.1 \\
GIST & 4.4 & 9.2 & 5.1 \\
GloVe & 4.8 & 7.2 & 5.4 \\
Tiny5M & 29.5 & 24.8 & 32.1 \\
MSMARCO & 77.6 & 87.1 & 89.4 \\
AmazonBooks & 95.6 & 64.3 & 103.1 \\
DEEP100M & 454.5 & 450.7 & 458.1 \\
\bottomrule
\end{tabular*}
\end{table}

At the same graph degree, \rev{nearly all additional FlowShard index memory
comes from the flow-control test's projection codes and correction terms}.
Table~\ref{tab:memory-breakdown} shows how projection width \(L\) affects
memory, flow-control pass rate, recall, and QPS on four representative
datasets with fixed graphs. A larger \(L\) improves
admission selectivity, fixed-budget recall, and matched-recall QPS, but uses
more metadata. The remaining four datasets show the same trend.
\rev{Beyond vectors, neighbor IDs, and test metadata, DEEP100M retains
1.68~GiB of node arrays and 0.56~GiB of context and other overhead.}

\begin{table*}[t]
\centering
\caption{Resident memory breakdown and effect of projection width on fixed
graphs at \(k=100\). Memory (GiB) includes the CUDA context and excludes
search workspace. CAGRA uses the same degree \(D\). Test metadata comprises
packed projection codes and BF16 corrections. Pass rate and recall use
\(ef=512\). QPS is in thousands/s. Bold \(L\) denotes the default projection width.
-- denotes an unreached target.}
\label{tab:memory-breakdown}
\label{tab:projection-width}
\scriptsize
\setlength{\tabcolsep}{2pt}
\renewcommand{\arraystretch}{1.05}
\begin{tabular*}{\textwidth}{@{\extracolsep{\fill}}lrrrrrrrrr@{}}
\toprule
Dataset & \(D\) & \(L\) & CAGRA memory & Test metadata & FlowShard memory & Pass rate & Recall & QPS@0.90 & QPS@0.95 \\
\midrule
\multirow{3}{*}{DBpedia-3072} & 64 & 32 & 12.4 & 1.2 & 13.4 & 29.6\% & 98.1\% & 87.5 & 72.3 \\
 & 64 & \textbf{96} & 12.4 & 3.1 & 15.3 & 25.0\% & 98.5\% & 105.6 & 101.9 \\
 & 64 & 192 & 12.4 & 6.0 & 18.2 & 23.6\% & 98.6\% & 110.8 & 110.8 \\
\addlinespace[2pt]
\multirow{3}{*}{GIST} & 64 & 8 & 4.4 & 0.6 & 5.0 & 30.5\% & 95.4\% & 111.4 & 68.2 \\
 & 64 & \textbf{96} & 4.4 & 3.2 & 7.6 & 19.5\% & 98.5\% & 274.8 & 205.7 \\
 & 64 & 160 & 4.4 & 5.1 & 9.5 & 18.8\% & 98.7\% & 286.8 & 216.6 \\
\addlinespace[2pt]
\multirow{3}{*}{GloVe} & 64 & 8 & 1.7 & 0.6 & 2.3 & 32.3\% & 79.8\% & 55.1 & -- \\
 & 64 & \textbf{32} & 1.7 & 1.4 & 3.2 & 21.6\% & 83.6\% & 130.3 & 59.5 \\
 & 64 & 56 & 1.7 & 2.3 & 4.0 & 18.5\% & 85.1\% & 166.5 & 74.8 \\
\addlinespace[2pt]
\multirow{2}{*}{DEEP100M} & 32 & 8 & 48.3 & 23.8 & 73.8 & 30.1\% & 93.4\% & 600.8 & 368.5 \\
 & 32 & \textbf{16} & 48.3 & 35.8 & 85.7 & 26.5\% & 95.1\% & 709.6 & 481.8 \\

\bottomrule
\end{tabular*}
\end{table*}

We also adjust graph degree together with \(L\) to obtain
\rev{one lower-memory configuration per dataset, specified in
Sec.~\ref{sec:eval-setup} and shown by the dashed curves in
Fig.~\ref{fig:qps-recall}.} Table~\ref{tab:search-peak-memory} compares their resident memory with that
of default FlowShard, CAGRA, and Jasper.

\begin{table}[t]
\centering
\caption{Resident index memory (GiB), including the CUDA context,
measured as in Table~\ref{tab:memory-breakdown}.
CAGRA uses degree 64, and FlowShard uses the configurations in
Sec.~\ref{sec:eval-setup}.}
\label{tab:search-peak-memory}
\scriptsize
\setlength{\tabcolsep}{2pt}
\renewcommand{\arraystretch}{1.05}
\begin{tabular*}{\columnwidth}{@{\extracolsep{\fill}}lrrrr@{}}
\toprule
Dataset & CAGRA & Jasper & FlowShard & FlowShard, lower-memory \\
\midrule
DBpedia-1536 & 6.5 & 9.4 & 9.7 & 7.0 \\
DBpedia-3072 & 12.4 & 17.9 & 15.3 & 12.7 \\
GIST & 4.4 & 6.2 & 7.6 & 4.7 \\
GloVe & 1.7 & 2.3 & 3.2 & 1.9 \\
Tiny5M & 8.9 & 10.5 & 15.6 & 10.5 \\
MSMARCO & 41.2 & 47.6 & 62.7 & 43.6 \\
AmazonBooks & 27.1 & 31.0 & 46.4 & 29.3 \\
DEEP100M & 60.3 & 68.1 & 85.7 & 73.8 \\
\bottomrule
\end{tabular*}
\end{table}

\phantomsection\label{par:deep-memory}
On Blackwell's seven smaller datasets, these lower-memory configurations use
\(1.03\times\)--\(1.18\times\) CAGRA's resident memory while retaining
\(1.0\times\)--\(5.5\times\) its QPS at matched recall for \(k=100\). On DEEP100M, FlowShard's edge metadata requires reducing the degree to 32,
whereas CAGRA keeps degree 64 on both GPUs. On Blackwell, the default
\(L=16\) configuration occupies 85.7~GiB versus CAGRA's 60.3~GiB,
achieving \rev{\(1.6\times\) and \(1.5\times\) its QPS at 0.98 recall for
\(k=10\) and \(k=100\)}. \rev{Reducing \(L\) to 8 lowers the resident index
to 73.8~GiB, with corresponding QPS ratios of \(1.3\times\) and
\(1.0\times\).} This configuration also fits the 80~GB A100, occupying
73.6~GiB versus CAGRA's 60.1~GiB. There, its QPS is
\(1.1\times\) CAGRA's at 0.90 recall and \(0.8\times\) at 0.98,
reflecting a larger throughput trade-off under the tighter capacity limit.

\subsection{Microarchitectural Characterization}
\label{sec:eval-profiling}

We extend Table~\ref{tab:bottleneck-characterization} across datasets by
isolating visited-state cost from exact-distance work. We retain FlowShard's
admission and search decisions but add an independent inline claim for every
raw neighbor, without affecting the frontier or results. Across ten
repetitions at three budgets per dataset, mean recall agrees within three
standard errors and candidate-work counts differ by at most 0.61\%.
\rev{The slowdown at matched recall in Table~\ref{tab:visited-volume-controls},
with nearly unchanged exact-distance work and 1,000 queries per launch,
shows that concurrent candidates and queries do not fully hide this
visited-state cost.}

We next test whether candidate-volume reduction alone provides the same
benefit. A deterministic hash of query, parent, and neighbor IDs replaces
the admission test, keeping \(1/4.5\) of candidates or approximately
matching FlowShard's exact-distance volume.
\rev{Table~\ref{tab:visited-volume-controls} shows that the fixed-rate
hash control does not match exact-distance work, while exact-volume matching
loses recall. Neither control recovers FlowShard's throughput at jointly
reachable recall targets.} Thus, useful candidate selection, not volume
reduction alone, preserves search quality and throughput.

\begin{table*}[t]
\centering
\caption{Visited and volume-matched controls at \(k=100\).
Hash rate keeps \(1/4.5\) of candidates and hash exact
approximately matches FlowShard's exact-distance volume.
Claims, exact evaluations, and QPS at \(ef=512\) are ratios to FlowShard and
recall is absolute. The Claims column counts visited probes. Slowdown ranges use recall targets within both measured sweeps:
0.90, 0.95, 0.97, 0.98, and 0.99 for added claims, and 0.90, 0.95, and 0.98
for hash controls. -- indicates that no target lies within both sweeps.
All runs use raw FP32 vectors and 1,000 queries on the same graph within each dataset.}
\label{tab:visited-volume-controls}
\scriptsize
\setlength{\tabcolsep}{1.5pt}
\renewcommand{\arraystretch}{1.05}
\begin{tabular*}{\textwidth}{@{\extracolsep{\fill}}lcccccccccc@{}}
\toprule
 & Added claims & \multicolumn{4}{c}{Hash rate, \(ef=512\)}
 & \multicolumn{3}{c}{Hash exact, \(ef=512\)}
 & \multicolumn{2}{c}{Slowdown at matched recall} \\
\cmidrule(lr){3-6}\cmidrule(lr){7-9}\cmidrule(lr){10-11}
Dataset & Slowdown & Claims & Exact & Recall & QPS
& Exact & Recall & QPS & Hash rate & Hash exact \\
\midrule
DBpedia-1536 & \(1.2\)--\(1.3\times\) & 0.92 & 2.02 & 0.928 & 0.50 & 1.22 & 0.808 & 0.82 & \(12.2\times\) & -- \\
DBpedia-3072 & \(1.1\times\) & 0.92 & 2.01 & 0.926 & 0.49 & 1.21 & 0.804 & 0.80 & \(6.8\)--\(12.9\times\) & \(20.0\times\) \\
GIST & \(1.3\)--\(1.4\times\) & 1.19 & 2.04 & 0.802 & 0.51 & 1.13 & 0.552 & 0.87 & \(8.8\)--\(14.4\times\) & \(19.1\times\) \\
GloVe & \(2.3\times\) & 1.08 & 1.67 & 0.659 & 0.76 & 1.09 & 0.535 & 1.04 & \(7.2\times\) & -- \\
Tiny5M & \(1.6\)--\(1.7\times\) & 1.17 & 1.63 & 0.703 & 0.65 & 1.08 & 0.508 & 0.92 & \(12.3\)--\(14.5\times\) & \(22.1\times\) \\
MSMARCO & \(1.2\)--\(1.4\times\) & 0.98 & 1.85 & 0.916 & 0.48 & 1.17 & 0.779 & 0.73 & \(8.2\)--\(15.7\times\) & \(27.0\times\) \\
AmazonBooks & \(1.5\times\) & 1.10 & 1.93 & 0.803 & 0.67 & 1.16 & 0.600 & 1.01 & \(10.7\times\) & -- \\
DEEP100M & \(1.4\)--\(2.2\times\) & 0.93 & 1.38 & 0.634 & 0.84 & 1.12 & 0.517 & 0.93 & \(12.0\times\) & -- \\
\bottomrule
\end{tabular*}
\end{table*}

We then compare sharded and centralized frontiers under the same CTA-wide
admission-threshold rule at matched recall. Table~\ref{tab:ncu-datasets}
reports pre-exact costs for flow control, visited claiming, and compaction,
and frontier-coordination costs for selection, reset, and exchange.
Added claims raise the former, while centralization increases
the latter. \rev{Sharding improves uninstrumented QPS by
\(2.0\times\)--\(8.4\times\) at \(k=100\) across two recall targets per
dataset (16 points). Eligible warps also
increase with sharding on all eight datasets.}
\begin{table}[t]
\centering
\caption{Absolute phase costs (million cycles/query) and eligible warps on
Blackwell, \(k=100\). Pre-exact compares plain/inline-added-claims at \(ef=384\).
Frontier coordination compares sharded/centralized layouts at recall 0.98, except
GloVe (0.95) and AmazonBooks (0.90), using one threshold rule. Eligible warps
use the 128-query profile of Table~\ref{tab:bottleneck-characterization}.}
\label{tab:ncu-datasets}
\scriptsize
\setlength{\tabcolsep}{1.5pt}
\begin{tabular*}{\columnwidth}{@{\extracolsep{\fill}}lrrrrrr@{}}
\toprule
 & \multicolumn{2}{c}{Pre-exact}
 & \multicolumn{2}{c}{Frontier coordination}
 & \multicolumn{2}{c}{Eligible warps} \\
\cmidrule(lr){2-3}\cmidrule(lr){4-5}\cmidrule(lr){6-7}
Dataset & Plain & Added claims & Sharded & Centralized & Sharded & Centralized \\
\midrule
DBpedia-1536 & 3.12 & 4.16 & 0.78 & 7.93 & 0.16 & 0.05 \\
DBpedia-3072 & 3.97 & 5.20 & 1.12 & 9.11 & 0.12 & 0.05 \\
GIST & 2.82 & 4.02 & 1.02 & 10.54 & 0.16 & 0.07 \\
GloVe & 1.08 & 2.73 & 5.36 & 59.77 & 0.18 & 0.07 \\
Tiny5M & 1.80 & 3.38 & 1.93 & 21.59 & 0.17 & 0.07 \\
MSMARCO & 2.09 & 2.98 & 0.62 & 6.69 & 0.18 & 0.06 \\
AmazonBooks & 1.42 & 3.00 & 0.52 & 5.35 & 0.18 & 0.06 \\
DEEP100M & 0.50 & 0.85 & 1.97 & 28.90 & 0.17 & 0.07 \\

\bottomrule
\end{tabular*}
\end{table}

Table~\ref{tab:full-ablation} reports both single-mechanism variants and
\emph{w/o both} at matched recall for \(k=10\) and \(k=100\) on all eight
datasets. \rev{For MSMARCO, the product of the two single-mechanism slowdown
ratios is \(1.5\times\) and \(2.5\times\) the \emph{w/o both} ratio for
\(k=10\) and 100, respectively, showing their complementary effects.}
Flow control alone beats CAGRA on GIST
and DBpedia-3072 at recall 0.98 for both result sizes. In a separate
\(k=100\) control, adding a 2,048-slot shared-memory visited cache with
global fallback improves FlowShard by 1\%--8\% at matched recall on the
seven smaller datasets. This cache is not used in the main QPS--recall
curves. CAGRA keeps its native visited handling.

\begin{table*}[t]
\centering
\caption{Complete \(2\times2\) ablation at matched recall on all eight datasets.
Slowdown is relative to FlowShard at recall 0.98, except
AmazonBooks (0.90). Within each dataset, all designs use raw FP32 vectors
and the same queries. QPS is measured without
instrumentation and interpolated logarithmically at the target recall.}
\label{tab:full-ablation}
\scriptsize
\setlength{\tabcolsep}{2pt}
\renewcommand{\arraystretch}{1.05}
\begin{tabular*}{\textwidth}{@{\extracolsep{\fill}}lcccccccc@{}}
\toprule
 & \multicolumn{4}{c}{\(k=10\)} & \multicolumn{4}{c}{\(k=100\)} \\
\cmidrule(lr){2-5}\cmidrule(lr){6-9}
Dataset & FlowShard & \shortstack{w/o flow\\control}
& \shortstack{w/o warp\\sharding} & w/o both
& FlowShard & \shortstack{w/o flow\\control}
& \shortstack{w/o warp\\sharding} & w/o both \\
\midrule
DBpedia-1536 & \(1.0\times\) & \(4.6\times\) & \(2.1\times\) & \(5.6\times\) & \(1.0\times\) & \(4.3\times\) & \(3.7\times\) & \(6.9\times\) \\
DBpedia-3072 & \(1.0\times\) & \(5.0\times\) & \(2.0\times\) & \(6.4\times\) & \(1.0\times\) & \(4.4\times\) & \(2.7\times\) & \(7.8\times\) \\
GIST & \(1.0\times\) & \(5.5\times\) & \(1.8\times\) & \(6.9\times\) & \(1.0\times\) & \(5.4\times\) & \(2.5\times\) & \(7.2\times\) \\
GloVe & \(1.0\times\) & \(3.6\times\) & \(4.1\times\) & \(5.8\times\) & \(1.0\times\) & \(3.6\times\) & \(5.7\times\) & \(6.5\times\) \\
Tiny5M & \(1.0\times\) & \(3.5\times\) & \(2.3\times\) & \(5.7\times\) & \(1.0\times\) & \(3.6\times\) & \(3.6\times\) & \(4.6\times\) \\
MSMARCO & \(1.0\times\) & \(4.2\times\) & \(1.5\times\) & \(4.1\times\) & \(1.0\times\) & \(5.2\times\) & \(2.6\times\) & \(5.4\times\) \\
AmazonBooks & \(1.0\times\) & \(3.3\times\) & \(4.4\times\) & \(9.2\times\) & \(1.0\times\) & \(3.0\times\) & \(4.4\times\) & \(5.5\times\) \\
DEEP100M & \(1.0\times\) & \(2.3\times\) & \(6.4\times\) & \(6.9\times\) & \(1.0\times\) & \(2.5\times\) & \(11.8\times\) & \(9.8\times\) \\
\bottomrule
\end{tabular*}
\end{table*}

\subsection{Candidate-Flow Reduction}
\label{sec:eval-candidate-flow}

To relate these phase costs to the candidate stream, we measure the work
reaching each state boundary at
\(k=100\), \(ef=512\), and 1,000 queries per dataset.
\rev{A \emph{reference epoch} is one CTA-loop iteration that selects the
currently expandable shard heads and processes their neighbors. We count
raw candidates, exact evaluations, and frontier insertions separately.
For each, \(C\) is the total over \(Q\) queries and \(E\) reference epochs.}
The per-query and per-epoch means are \(C/Q\) and \(C/E\).
\rev{All counts come from the same runs. Thus,
\((C/Q)/(C/E)=E/Q\) holds for each count, where \(E/Q\)
ranges from 72.3 to 78.2 reference epochs per query across datasets.}
\rev{For example, DEEP100M averages approximately 78 epochs, 18,014 raw
candidates, 2,746 exact evaluations, and 1,237 insertions per query,
corresponding to approximately 230, 35, and 16 candidates per epoch,
respectively.}
Expansion counts are larger because multiple shards can expand in one epoch:
\phantomsection\label{par:concurrent-expansions}the eight warp shards average 7.11--7.47 expansions per reference epoch.
Flow control and duplicate suppression reduce the resulting stream to
35--60 exact evaluations (\(X\)) and 11.5--15.8 frontier insertions (\(Y\))
per epoch. With 16 micro-frontier paths, this is fewer than one insertion
per path on average. These measured streams inform the parameter analysis below.

\subsection{Parallelism Verification}
\label{sec:eval-sensitivity}

\begin{figure}[!t]
\centering
\includegraphics[width=\columnwidth]{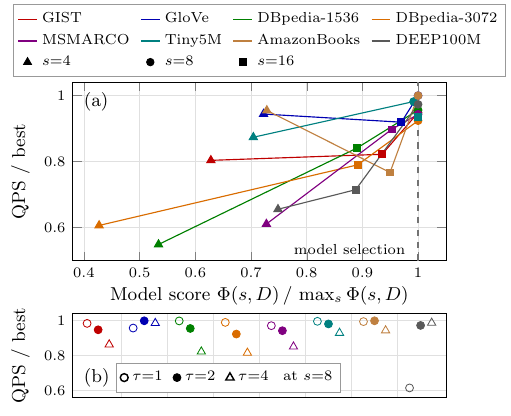}
\caption{Parallelism parameter model compared with measured QPS at
\(k=100\). QPS is relative to the best of six \((s,\tau)\) configurations and
geometrically averaged over the recall targets each configuration reaches.
(a) Shard counts at \(\tau=2\). Each line joins one dataset's three shard
counts in order of model score, normalized by the maximum score.
(b) Micro-frontier counts at \(s=8\), one column per dataset, where
Eq.~\eqref{eq:insertion-waves} favors \(\tau=2\).}
\label{fig:design-sensitivity}
\end{figure}

Using these counts per reference epoch, we calibrate \(X_\alpha(D)\) and
\(Y_\alpha(D)\) and hold them fixed while
evaluating six \((s,\tau)\) configurations on all eight datasets: \((4,2)\),
\((8,1)\), \((8,2)\), \((8,4)\), \((16,1)\), and \((16,2)\). Residency follows
from static limits on registers, shared memory, and threads.
\rev{We compute model scores from the calibrated candidate counts and residency.}
\rev{The main comparisons use \((8,2)\) as a common default across datasets.}
With these inputs, the model in
Sec.~\ref{sec:analysis-parameter-prediction} favors \((8,2)\) on seven
datasets \rev{and \((16,1)\) on Tiny5M. Tiny5M's 60 exact evaluations per epoch
are the most among these workloads.
The model score \(\Phi\) therefore favors \(s=16\) there by less than 1\%}.
Figure~\ref{fig:design-sensitivity} compares the model with the
measurements, normalizing each workload to its best measured QPS.

\phantomsection\label{par:model-loss}
At reachable recall \(\ge 0.95\), \rev{configurations favored by the
model} are within 12\% of best measured QPS, with geometric-mean gaps
below 4\% on GIST, GloVe, and DEEP100M.

\rev{Measured residency explains the effect of shard count on CTA concurrency. For
\((s,\tau)=(4,2)\), \(N_{\mathrm{res}}\) is 5 on DBpedia-1536, 4 on
DBpedia-3072, 6 on GIST, and 7 on the other five datasets. Both \((8,1)\) and
\((8,2)\) permit three CTAs per SM. The \((8,4)\) configuration also permits
three except on DBpedia-3072, where shared memory limits it to two. Both
configurations with 16 shards permit only one. Registers otherwise limit
configurations with 8 or 16 shards, while shared memory limits those with
four shards on GIST and the two DBpedia datasets.}

Within each shard, Fig.~\ref{fig:design-sensitivity}b shows that \(\tau=2\) lies
within 7\% of the best count on every dataset. Frontier quality can also
shift the measured optimum with recall: \rev{DEEP100M favors \(\tau=4\)
at recall 0.95--0.98, but \(\tau=2\) at 0.99 and above.}
We next examine the resulting frontier quality.

\subsection{Frontier Quality and Scope}
\label{sec:eval-frontier-balance}

Selecting heads within each shard can change which vertices are expanded.
We therefore compare them with the centralized ordering in
Table~\ref{tab:frontier-rank-diagnostic} at a fixed budget of \(ef=512\).
For each selected vertex, the rank starts at zero and counts better
unexpanded active candidates in the corresponding centralized ordering. The mean pools all selections, \rev{and
P95 is the 95th percentile across queries of their mean normalized ranks}, with
five repetitions averaged. The ranks show that selected heads remain near
the centralized top \(s\) region. Across repetitions, the normalized mean rank changes by at
most 0.013 and the top \(s\) hit rate by 0.34 percentage points. \rev{This
variation arises because concurrent appends can change the compacted order,
even though destination assignment is deterministic for a given order.}
We therefore average recall over repeated runs for comparisons at matched recall. \rev{Table~\ref{tab:load-balance-diagnostic} also shows balanced
source claim counts per query. Together, these measurements support both
selection quality and balanced execution.}

\begin{table}[t]
\centering
\caption{Frontier quality at \(k=100\), \(ef=512\).
P95 is the 95th percentile of mean normalized ranks per query. Recall is the achieved
mean at the fixed budget \(\pm\) sample standard deviation over five repetitions.}
\label{tab:frontier-rank-diagnostic}
\scriptsize
\setlength{\tabcolsep}{1.5pt}
\begin{tabular*}{\columnwidth}{@{\extracolsep{\fill}}lrrrr@{}}
\toprule
Dataset & Recall & Avg. rank/\(s\) & P95 rank/\(s\) & Top \(s\) hit \\
\midrule
DBpedia-1536 & \(0.9864\pm0.0004\) & 1.29 & 1.50 & 54.6\% \\
DBpedia-3072 & \(0.9854\pm0.0002\) & 1.28 & 1.49 & 54.7\% \\
GIST & \(0.9845\pm0.0003\) & 1.23 & 1.44 & 56.8\% \\
GloVe & \(0.8361\pm0.0004\) & 1.15 & 1.40 & 59.5\% \\
Tiny5M & \(0.9611\pm0.0002\) & 1.16 & 1.37 & 58.4\% \\
MSMARCO & \(0.9912\pm0.0003\) & 1.28 & 1.54 & 55.0\% \\
AmazonBooks & \(0.9323\pm0.0004\) & 1.18 & 1.46 & 59.2\% \\
DEEP100M & \(0.9509\pm0.0007\) & 1.17 & 1.40 & 59.1\% \\

\bottomrule
\end{tabular*}
\end{table}

\begin{table}[t]
\centering
\caption{Warp-shard load balance at \(k=100\), \(ef=512\).
Active shards are averaged over epochs. Load counts successfully claimed
candidates per source shard. Ratios divide each query's maximum count by
its mean across shards. Avg. and P95 report the mean and 95th percentile
across queries.}
\label{tab:load-balance-diagnostic}
\scriptsize
\setlength{\tabcolsep}{1.5pt}
\begin{tabular*}{\columnwidth}{@{\extracolsep{\fill}}lcccc@{}}
\toprule
& & & \multicolumn{2}{c}{Claim load} \\
\cmidrule(lr){4-5}
Dataset & Active shards & Util. & Avg. & P95 \\
\midrule
DBpedia-1536 & 7.45/8 & 93.1\% & \(1.21\times\) & \(1.40\times\) \\
DBpedia-3072 & 7.45/8 & 93.2\% & \(1.21\times\) & \(1.40\times\) \\
GIST         & 7.30/8 & 91.2\% & \(1.16\times\) & \(1.28\times\) \\
GloVe        & 7.11/8 & 88.9\% & \(1.13\times\) & \(1.24\times\) \\
Tiny5M       & 7.19/8 & 89.9\% & \(1.12\times\) & \(1.21\times\) \\
MSMARCO      & 7.47/8 & 93.3\% & \(1.18\times\) & \(1.35\times\) \\
AmazonBooks  & 7.34/8 & 91.7\% & \(1.18\times\) & \(1.37\times\) \\
DEEP100M     & 7.20/8 & 90.0\% & \(1.14\times\) & \(1.26\times\) \\
\bottomrule
\end{tabular*}
\end{table}

\phantomsection\label{par:scope-limits}
Selections outside the centralized top \(s\) set can require extra
expansions when useful entries concentrate in a few micro-frontiers.
This can occur with highly skewed neighborhoods or narrow promising paths.
Independent head selection preserves the best exposed candidate but not the
centralized top \(s\) order. \rev{Search time at matched recall includes the additional
expansions needed to reach the target.} Admission can also affect traversal: diagnostics find that
2.3\%--6.9\% of
admission tests reject a candidate whose exact distance would pass the same
threshold, while at least 87\% of the true neighbors affected by such a
rejection are still returned. \rev{These measurements use graphs with a fixed degree. Graphs with varying
degrees can use the same adjacency layout sized by their maximum degree,
allowing flow control and warp sharding to process valid neighbors in the
same way.}

\subsection{Query-Batch Scalability}
\label{sec:eval-query-batch}

We now examine query-level concurrency.
When few queries are available, one CTA per query leaves most SMs idle.
\rev{Following CAGRA's multi-CTA approach, we therefore extend FlowShard to
multiple CTAs per query, retaining warp-sharded frontier state within each
CTA.} The CTAs share query-local visited state and merge their results at
completion. \rev{For each query batch size \(B\), FlowShard sweeps 8--96 CTAs
per query and expansion budgets of 8--450 per CTA, depending on the dataset.
We also sweep CAGRA's single-CTA, multi-CTA, and auto modes with their
search parameters. Table~\ref{tab:low-batch} compares their best QPS at
matched recall.} FlowShard remains faster at batches 1--8 on all
eight datasets over the shared practical recall range. \rev{Thus, warp-local
state decomposition complements multi-CTA parallelism.}

\begin{table}[t]
\centering
\caption{Multi-CTA FlowShard/CAGRA speedup on Blackwell, \(k=100\),
at FlowShard frontier points with recall \(\ge 0.90\) that CAGRA reaches.
CAGRA includes all three modes and uses degree 64 on every dataset.}
\label{tab:low-batch}
\scriptsize
\setlength{\tabcolsep}{1.2pt}
\begin{tabular*}{\columnwidth}{@{\extracolsep{\fill}}lcccc@{}}
\toprule
Dataset & \(B=1\) & \(B=2\) & \(B=4\) & \(B=8\) \\
\midrule
DBpedia-1536 & 2.05--2.44 & 1.87--2.26 & 1.86--3.56 & 2.41--4.07 \\
DBpedia-3072 & 2.11--2.85 & 2.08--2.94 & 2.25--4.55 & 2.77--5.69 \\
GIST & 1.64--1.99 & 1.57--1.75 & 1.49--2.26 & 1.37--3.49 \\
GloVe & 1.04--1.89 & 1.24--1.99 & 1.55--2.37 & 1.73--3.00 \\
Tiny5M & 1.87 & 1.44--1.73 & 1.51--1.63 & 1.47--2.14 \\
MSMARCO & 1.84--2.10 & 1.75--2.00 & 1.70--2.45 & 1.66--2.78 \\
AmazonBooks & 1.56--1.98 & 1.52--1.82 & 1.48--1.70 & 1.34--1.58 \\
DEEP100M & 1.56--1.87 & 1.49--1.81 & 1.40--1.66 & 1.14--1.59 \\
\bottomrule
\end{tabular*}
\end{table}

\section{Related Work}
\label{sec:related-work}

Early GPU nearest-neighbor search used data-parallel exhaustive
\(k\)-NN~\cite{garcia2008fast} and quantized search with PQ, OPQ, PQT, and
FAISS~\cite{jegou2011product,ge2013optimized,wieschollek2017efficient,johnson2021billion},
while ScaNN and RaBitQ further improve approximate distance
evaluation~\cite{guo2020accelerating,gao2024rabitq}. Graph-based ANNS instead
walks a proximity graph built by NN-Descent, NSW, HNSW, EFANNA, NSG, or
NGT~\cite{dong2011efficient,malkov2014approximate,malkov2020efficient,fu2016efanna,fu2019nsg,iwasaki2018optimization},
and DiskANN, SPANN, FreshDiskANN, and ParlayANN extend it to storage, updates,
and multicore
processors~\cite{subramanya2019diskann,chen2021spann,singh2021freshdiskann,manohar2023parlayann}.
Within graph search, FINGER~\cite{chen2022finger} and probabilistic
routing~\cite{lu2024probabilistic} use inexpensive distance or angle estimates
to bypass unnecessary exact-distance evaluations. These graph search loops
primarily target CPUs, whereas GPU execution also requires organizing the
resulting candidate work across parallel threads. To exploit this parallelism, SONG maps graph traversal to warps with
open-addressed visited state
and bounded queues~\cite{zhao2020song}, GGNN and GANNS co-design graphs with
GPU construction and search~\cite{groh2019ggnn,yu2022ganns}, and GPU
NN-Descent, Tagore, and GRNND accelerate graph
construction~\cite{wang2021fastknn,li2025tagore,li2025grnnd}. Beyond a single
GPU-resident index, BANG searches host-resident graphs with compressed vectors
on the GPU~\cite{karthik2024bang}, and PathWeaver targets multi-GPU
search~\cite{kim2025pathweaver}. Related GPU graph analytics such as Gunrock,
GraphBLAST, multi-GPU traversal, EMOGI, and Meerkat also organize frontiers,
load balance, and memory
placement~\cite{wang2015gunrock,yang2019graphblast,pan2015multigpu,min2020emogi,concessao2023meerkat,jatala2019adaptive,raval2017dynamic},
but they do not manage the per-query visited and ordered-frontier state of
ANNS.

\phantomsection\label{par:related-comparison}
\rev{Next, we compare FlowShard with the baselines CAGRA and Jasper. FlowShard builds on CAGRA's graph topology and the PKF projection test
of~\cite{lu2025kernel} while reorganizing the candidate-state path. CAGRA
provides fixed-degree graphs with single-CTA and multi-CTA search
modes~\cite{ootomo2023cagra}. FlowShard runs its own search kernel on the
supplied adjacency. Its flow-control stage adapts the projection
geometry and correction formula of~\cite{lu2025kernel} into warp-parallel
admission, in which source-warp
lanes test edge-aligned codes against the shard's active-frontier threshold
before any visited access. This placement limits the work entering visited
claiming, while warp sharding distributes subsequent frontier updates. As for Jasper, \rev{it uses RaBitQ, combining it with a GPU Vamana index and batch
updates~\cite{mccoy2026jasper}. Its RaBitQ path accelerates distance
evaluation for a centralized CTA-wide sorted frontier and suppresses duplicates by sorting
without a separate visited table. In contrast, FlowShard admits work before visited
claiming, evaluates exact distances only for admitted, newly claimed
candidates, and keeps results in persistent warp- and lane-owned windows
for later expansion.}}

\section{Conclusion}
\label{sec:conclusion}

FlowShard reduces visited-claim and ordered-frontier serialization in GPU
graph-based ANNS through flow control and warp sharding. It regulates candidates
before visited claiming, balances exact-distance evaluation, and maintains
independent lane-owned micro-frontiers within one query CTA by default. On
Blackwell at 0.98 recall, it is up to \(6.6\times\) faster than the
better of CAGRA and Jasper.

\bibliographystyle{IEEEtran}
\bibliography{flowshard_refs_final}

\section*{AI use}
LLMs were used for language editing and programming assistance.
The authors are responsible for the final manuscript and code.

\end{document}